\documentclass[10pt,journal,compsoc]{IEEEtran}
\usepackage[T1]{fontenc}
\usepackage[nocompress]{cite}
\usepackage{amsmath,amssymb}
\usepackage{graphicx}
\usepackage[table]{xcolor}
\usepackage{booktabs}
\usepackage{xspace}
\usepackage{listings}
\usepackage{enumitem}
\usepackage{placeins}
\usepackage{longtable}
\usepackage{colortbl}
\usepackage{tabularx}
\usepackage{pifont}
\usepackage{tcolorbox}
\usepackage{tikz}
\usetikzlibrary{arrows.meta,positioning,fit,backgrounds}
\usepackage{pgfplots}
\pgfplotsset{compat=1.17}
\usepackage{algorithm}
\usepackage{algorithmic}
\usepackage{microtype}
\PassOptionsToPackage{hyphens}{url}
\usepackage[hidelinks]{hyperref}
\providecommand{\Description}[2][]{}
\newcommand{\tool}{\textnormal{\textsc{HashTrace}}\xspace}
\newcommand{\hashdos}{HashDoS\xspace}
\newcommand{\bench}{\textnormal{\textsc{FloodBench}}\xspace}  % benchmark name; rename here

\definecolor{draftred}{RGB}{155,35,35}
\definecolor{figureblue}{RGB}{235,242,248}

\newcommand{\code}[1]{\texttt{#1}}
\newcommand{\artifact}[1]{\path{#1}}

\lstdefinestyle{hashtrace}{language=C++,basicstyle=\small\ttfamily,
  numbers=left,numberstyle=\scriptsize\color{gray},numbersep=7pt,
  frame=single,breaklines=true,columns=fullflexible,keepspaces=true,
  showstringspaces=false,commentstyle=\color{gray},tabsize=2,
  captionpos=b}
\definecolor{codeink}{RGB}{38,43,50}
\definecolor{codeaccent}{RGB}{42,69,96}
\definecolor{codestring}{RGB}{55,96,83}
\definecolor{codemuted}{RGB}{120,126,133}
\definecolor{codepaper}{RGB}{247,248,250}
\definecolor{coderule}{RGB}{202,207,213}
\lstdefinestyle{hashtrace-example}{style=hashtrace,
  basicstyle=\small\fontencoding{T1}\fontfamily{lmtt}\selectfont\color{codeink},
  frame=tb,rulecolor=\color{coderule},framerule=0.4pt,
  backgroundcolor=\color{codepaper},framesep=6pt,
  xleftmargin=22pt,xrightmargin=0pt,framexleftmargin=22pt,
  numbersep=10pt,numberstyle=\scriptsize\sffamily\color{codemuted},
  keywordstyle=\color{codeaccent}\bfseries,
  stringstyle=\color{codestring},commentstyle=\color{codemuted}\itshape,
  emph={insert},emphstyle=\color{codeaccent}\bfseries,
  columns=fixed,basewidth=0.5em,upquote=true,
  breakatwhitespace=true,breakindent=1em,
  aboveskip=\medskipamount,belowskip=\medskipamount,
  abovecaptionskip=7pt,belowcaptionskip=0pt}
\lstdefinestyle{hashtrace-fix}{style=hashtrace-example,
  numbers=none,xleftmargin=8pt,framexleftmargin=8pt}

\definecolor{tracepath}{RGB}{38,86,112}
\definecolor{tracerisk}{RGB}{142,66,55}
\definecolor{hlwash}{RGB}{223,235,247}
\definecolor{hlink}{RGB}{31,86,140}
\newcommand{\hltok}[1]{\begingroup\setlength{\fboxsep}{1pt}%
  \kern-1pt\colorbox{hlwash}{\color{hlink}\bfseries#1}\kern-1pt\endgroup}

\newcommand{\subhead}[1]{\par\medskip\noindent{\normalcolor\bfseries\itshape #1}\hspace{0.6em}}
\newcounter{hdefn}

\newcommand{\rev}[1]{#1}
\newcommand{\revnew}[1]{#1}
\lstdefinestyle{figurecode}{style=hashtrace-example,
  basicstyle=\footnotesize\fontencoding{T1}\fontfamily{lmtt}\selectfont\color{codeink},
  frame=none,backgroundcolor=\color{white},
  xleftmargin=12pt,xrightmargin=0pt,framexleftmargin=0pt,
  numbersep=4pt,numberstyle=\scriptsize\color{codemuted},
  keywordstyle=\color{codeink}\bfseries,stringstyle=\color{codeink},
  emph={},columns=fullflexible,escapechar=@,
  aboveskip=7pt,belowskip=0pt}

\newtcolorbox{answerBox}[1][]{colback=gray!10,
   colframe=gray!10,
   boxrule=0.2mm,
   arc=0.5mm,
   width=\columnwidth,
   left=0.2mm,
   right=0.2mm,
   top=0.2mm,
   bottom=0.2mm,
   #1}

\lstdefinestyle{annotcode}{style=hashtrace,
  basicstyle=\footnotesize\fontencoding{T1}\fontfamily{lmtt}\selectfont\color{codeink},
  numbers=left,numberstyle=\scriptsize\sffamily\color{codemuted},numbersep=8pt,
  frame=single,rulecolor=\color{coderule},framerule=0.5pt,
  backgroundcolor=\color{codepaper},framesep=5pt,
  xleftmargin=17pt,framexleftmargin=17pt,xrightmargin=0pt,
  keywordstyle=\color{codeaccent}\bfseries,
  commentstyle=\color{codemuted}\itshape,
  stringstyle=\color{codestring},
  columns=fullflexible,escapechar=@,upquote=true,
  aboveskip=3pt,belowskip=1pt}

\lstdefinestyle{plaincode}{style=hashtrace,
  basicstyle=\scriptsize\ttfamily\color{codeink},
  numbers=left,numberstyle=\scriptsize\color{codemuted},numbersep=6pt,
  frame=none,backgroundcolor=,xleftmargin=12pt,framexleftmargin=0pt,
  keywordstyle=\bfseries,commentstyle=\color{codemuted}\itshape,
  columns=fullflexible,keepspaces=true,
  aboveskip=2pt,belowskip=0pt}

\newcommand{\paperauthors}{%
  \author{Shuangxiang~Kan, Penghao~Jiang, Yuelin~Wang, Jiaolong~Kong, Yuekang~Li, Xiao~Cheng, and~Xiaofei~Xie%
  \IEEEcompsocitemizethanks{%
    \IEEEcompsocthanksitem S. Kan, J. Kong, and X. Xie are with Singapore Management University, Singapore.\protect\\
    E-mail: \{sxkan, jlkong, xfxie\}@smu.edu.sg
    \IEEEcompsocthanksitem P. Jiang and Y. Li are with the University of New South Wales, Kensington, NSW, Australia.\protect\\
    E-mail: \{penghao.jiang, yuekang.li\}@unsw.edu.au
    \IEEEcompsocthanksitem Y. Wang is with the School of Cybersecurity, Tianjin University, Tianjin, China.\protect\\
    E-mail: 3020001251@tju.edu.cn
    \IEEEcompsocthanksitem X. Cheng is with Macquarie University, Sydney, NSW, Australia.\protect\\
    E-mail: xiao.cheng@mq.edu.au}%
  }%
}

\begin{document}
% \title{HashTrace: Detecting HashDoS in C++ via Reachability Analysis and Collision Validation}
\title{Collisions in Context: Detecting HashDoS Risks in C++ Software}
% Author block and affiliations are defined in macros.tex.
\paperauthors
% Running headers: journal name on the left, short author/title on the right.
\markboth{IEEE Transactions on Dependable and Secure Computing}%
{Kan \MakeLowercase{\textit{et al.}}: Collisions in Context: Detecting HashDoS Risks in C++ Software}
\IEEEtitleabstractindextext{%
\begin{abstract}
Hash-collision denial of service (\hashdos) exploits the worst-case behavior of hash tables by using colliding keys to increase computational costs and degrade service availability. Existing approaches identify weak hash algorithms or search for inputs that increase execution cost. However, a weak hash does not establish that an attacker controls the table's keys, and a costly execution does not establish that hash collisions caused the slowdown. Detecting this risk requires both identifying tables that can accumulate attacker-controlled collision keys and verifying that these collisions cause substantial performance degradation. We present \tool, an automated tool that addresses these challenges in C++ software through source analysis and targeted collision testing. To identify exposed tables, \tool relates attacker control over keys to hash behavior and the application constraints that govern key accumulation. To validate collision costs, it constructs collision workloads tailored to supported candidates and compares them with ordinary workloads, measuring the overhead attributable to collisions under the tested conditions. On 15 real-world open-source C++ projects, \tool identifies risks in 42 hash tables, of which \rev{36} have been fixed or confirmed by maintainers. We also construct \bench, a benchmark of 50 labeled C++ programs with 33 exploitable and 17 safe cases. Compared with Harm-DoS, SlowFuzz, PerfFuzz, and Singularity, \tool achieves broader coverage across the real-world projects and higher recall and $F_1$ on \bench. An ablation study shows how candidate analysis improves detection and targeted collision construction strengthens performance validation.
\end{abstract}
}
\maketitle
\IEEEdisplaynontitleabstractindextext
\IEEEpeerreviewmaketitle
\IEEEraisesectionheading{\section{Introduction}\label{sec:introduction}}

\IEEEPARstart{H}{ash-collision} denial of service (\hashdos) exploits the worst-case behavior of hash tables to exhaust computational resources~\cite{crosby2003algorithmic}. Hash tables normally provide near-constant-time insertion and lookup, but when many distinct keys fall into the same bucket, resolving collisions can require scanning a growing number of entries, causing a sequence of $n$ insertions to take $O(n^2)$ time in the worst case. For example, network software often uses hash tables to organize request fields, session identifiers, and subscription names supplied by clients. An attacker who can influence these keys may therefore impose disproportionate processing costs through syntactically valid inputs, occupying server resources and degrading service availability. \rev{Denial of service through such crafted but valid inputs is a recurring threat to network-facing software: recent studies report it in DNS software~\cite{li2024tudoor} and in Java web containers~\cite{lian2025drdos}.} In 2025, coordinated disclosures identified \hashdos vulnerabilities in multiple QUIC implementations, including LSQUIC (CVE-2025-24947)~\cite{bottinelli2025quichashdos,clarke2025lsquic}. NCC Group reported that experiments on one affected library showed a roughly 300-fold slowdown with 10,000 malicious concurrent connections~\cite{bottinelli2025quichashdos}. \rev{Independent testing of 16 QUIC implementations likewise uncovered logical vulnerabilities that lead to resource exhaustion and denial of service~\cite{wang2026quic}.} These weaknesses can escape testing with representative workloads, which may fail to expose the worst-case behavior caused by hash collisions~\cite{lemieux2018perffuzz}\rev{; in a study of 570 real-life performance issues, only 15\% involved revising test code, and most of the revised tests checked functional logic rather than performance~\cite{zhao2023performance}}.

Existing approaches relevant to \hashdos detection fall into two broad categories: \emph{hash-algorithm recognition} and \emph{performance-guided input generation}. The first category identifies potentially vulnerable hashing by matching implementations against models of known algorithms. Harm-DoS~\cite{weideman2022harmdos}, for example, combines structural matching with input--output checks to recognize weak hash implementations in binary executables. However, weak hash implementations that do not match its predefined models may go undetected. Even when a match is found, the result does not establish whether attacker-controlled input can reach the keys hashed by that function. The second category searches for inputs that increase execution cost. SlowFuzz~\cite{petsios2017slowfuzz} guides mutations using aggregate execution cost, PerfFuzz~\cite{lemieux2018perffuzz} uses execution counts at individual program locations, and Singularity~\cite{wei2018singularity} uses genetic programming to synthesize input patterns guided by execution cost. These methods can expose collision overhead without recognizing the hash algorithm, but their feedback provides only indirect guidance toward distinct keys that share a bucket. Higher execution cost may come from unrelated processing, mutations may disrupt existing collisions, and repeated input patterns need not produce additional distinct colliding keys. Consequently, finding costly executions does not necessarily yield a collision workload that can accumulate in the target table under the application's input limits and cleanup behavior.

These limitations give rise to two challenges for detecting \hashdos in real applications. \textbf{First, how to identify potential \hashdos risks?} Hash-algorithm recognition is limited by predefined models, and even a successful match provides no evidence that an attacker can populate the relevant table with colliding keys. The difficulty is to relate the hash implementation's behavior to the application's use of that table: external input may influence values rather than keys, and input limits or cleanup may prevent keys from accumulating. Identifying candidates therefore requires jointly assessing key control, hash predictability, collision feasibility, and key retention, including for hash implementations that do not match a known algorithm model. \textbf{Second, how to validate collision-induced performance degradation?} Performance-guided input generation can discover costly executions, but its feedback does not directly guide the construction of distinct keys that share a bucket. Mutations may disrupt existing collisions, while generated patterns may repeat the same key without increasing bucket occupancy. Validation therefore requires constructing collision workloads for the candidate's actual hash behavior and bucket configuration, within the identified key and population constraints. It must then distinguish collision overhead from other processing costs by comparing ordinary and colliding workloads of equal size under the same configuration.

To address these challenges, we present \tool for detecting \hashdos in C++ software. C++ is widely used in systems infrastructure\rev{, and its libraries are reused across a large open-source ecosystem~\cite{tang2022cpptpl}}, while inserting $n$ colliding keys into its standard unordered containers can require $O(n^2)$ work in the worst case~\cite{wg21_2023_n4950}. \textbf{To address the first challenge, \tool combines source and hash analysis to identify candidate tables.} It models hash-table operations and traces key provenance to assess attacker control, examines hash implementations and their parameters to assess predictability and collision feasibility, and analyzes input limits and cleanup to assess key accumulation. This connects hash behavior to the application's use of each table, allowing candidate identification beyond matches to known hash algorithms. \textbf{To address the second challenge, \tool validates candidates through targeted collision testing.} For supported candidates, it selects a construction strategy based on the analyzed hash behavior to generate distinct colliding keys. It compares ordinary and colliding workloads of equal size under the same configuration, using execution time and bucket occupancy to measure collision-induced overhead. Together with the source evidence, these measurements support assessment of each candidate's risk under the tested conditions.

We evaluate \tool on 15 real-world open-source C++ projects and identify \hashdos risks in 42 hash tables, of which \rev{36} have been fixed or confirmed by maintainers. The findings span request parsing, persistent session and subscription state, and file processing. To support a more systematic evaluation of \hashdos detection, we also construct \bench, a dataset of 50 labeled C++ programs comprising 33 exploitable and 17 safe cases. Compared with Harm-DoS, SlowFuzz, PerfFuzz, and Singularity, \tool achieves broader project coverage on real-world software and higher recall and $F_1$ on \bench. An ablation study of the components in \tool shows that recovering member and global containers improves recall, while analyzing key provenance, hash predictability, and key accumulation reduces false positives. Targeted collision construction in \tool further increases bucket concentration in the generated workloads, strengthening the evidence used for performance validation.

The contributions of this work are:
\begin{itemize}[leftmargin=*, topsep=2pt, itemsep=3pt, parsep=0pt]
    \item We present \tool, an automated tool for detecting \hashdos risks in C++ software. It combines source analysis with targeted collision testing to identify candidate hash tables and assess their performance degradation, producing findings supported by both application context and measurements of collision overhead.
    \item We organize \hashdos risk assessment around four conditions: key control, hash predictability, collision constructibility, and collision accumulation. Analyzing these conditions together connects potentially vulnerable hashing to attacker-controlled keys and the input limits and container lifetimes that determine whether collision workloads can accumulate.
    \item We introduce \bench, a benchmark of 50 labeled C++ programs comprising 33 exploitable and 17 safe cases. Labels are established by an independent collision oracle, and the benchmark provides source code, binaries, and fuzzing drivers to support comparisons between static and dynamic approaches.
    \item We evaluate \tool on 15 real-world C++ projects, identifying risks in 42 hash tables, with \rev{36} fixed or confirmed by maintainers. On \bench, it achieves higher recall and $F_1$ than four baselines, while ablation experiments demonstrate the contributions of candidate analysis and collision construction.
\end{itemize}

\section{Background}
\label{sec:background}

\subhead{Hash tables and collisions.}
Hash tables store each entry in one of many \emph{buckets} and use a hash function over the key to choose the bucket. When distinct keys hash to distinct values, entries spread across buckets, each bucket stays short, and insertion and lookup run in expected constant time. This guarantee is only probabilistic: keys that hash to the same value fall into one bucket, which the table resolves by scanning its entries one by one, so with $n$ keys in a single bucket an individual operation costs $O(n)$ and building the table costs $O(n^2)$. The C++ standard containers \code{unordered\_map} and \code{unordered\_multimap} permit exactly this worst case~\cite{wg21_2023_n4950}.

\begin{figure}[t]
\centering
\begin{tikzpicture}[x=1mm,y=1mm,font=\tiny,
  key/.style={draw=codemuted,fill=white,minimum width=5mm,minimum height=3.4mm,inner sep=0pt},
  slot/.style={draw=codemuted,fill=codepaper,minimum width=3.4mm,minimum height=3.4mm,inner sep=0pt},
  cell/.style={draw=hlink,fill=hlwash,text=hlink,minimum width=4.6mm,minimum height=3.4mm,inner sep=0pt},
  badcell/.style={cell,draw=tracerisk,fill=tracerisk!12,text=tracerisk},
  hash/.style={draw=codeink,rounded corners=1pt,minimum width=6.5mm,minimum height=5mm,inner sep=0pt},
  arr/.style={-{Latex[length=2.6pt]},line width=.35pt,draw=codemuted},
  chain/.style={line width=.35pt,draw=codemuted},
  panel/.style={font=\scriptsize\itshape},
  note/.style={font=\tiny,text=codemuted}]

% (a) distinct keys spread over the buckets: one key per bucket
\begin{scope}[shift={(10,0)}]
  \node[panel] at (16,5.5) {(a) typical keys};
  \foreach \i/\y in {1/0,2/-4,3/-8,4/-12}
    \node[key] (a\i) at (2.5,\y) {$k_{\i}$};
  \node[hash] (ah) at (13,-6) {$h$};
  \foreach \i in {1,...,4} \draw[arr] (a\i.east) -- (ah.west);
  \foreach \i/\y in {0/0,1/-4,2/-8,3/-12} {
    \node[slot] (ab\i) at (23,\y) {\i};
    \draw[arr] (ah.east) -- (19,-6) |- (ab\i.west);
  }
  \foreach \i/\j in {0/1,1/2,2/3,3/4} {
    \node[cell] (ac\i) at (29.5,{-4*\i}) {$k_{\j}$};
    \draw[chain] (ab\i.east) -- (ac\i.west);
  }
  \node[note,anchor=north] at (16,-15.5) {one key per bucket: each operation costs $O(1)$};
\end{scope}

% (b) crafted keys that all hash into the same bucket: one long chain
\begin{scope}[shift={(0,-26.5)}]
  \node[panel] at (26,5.5) {(b) crafted keys, predictable $h$};
  \foreach \i/\y in {1/0,2/-4,3/-8,4/-12}
    \node[key] (b\i) at (2.5,\y) {$k'_{\i}$};
  \node[hash] (bh) at (13,-6) {$h$};
  \foreach \i in {1,...,4} \draw[arr] (b\i.east) -- (bh.west);
  \foreach \i/\y in {0/0,1/-4,2/-8,3/-12} \node[slot] (bb\i) at (23,\y) {\i};
  \draw[arr] (bh.east) -- (19,-6) |- (bb1.west);
  \foreach \i/\j in {0/1,1/2,2/3,3/4}
    \node[badcell] (bc\i) at ({29.5+5.6*\i},-4) {$k'_{\j}$};
  \draw[chain,draw=tracerisk] (bb1.east) -- (bc0.west);
  \foreach \i/\k in {0/1,1/2,2/3} \draw[chain,draw=tracerisk] (bc\i.east) -- (bc\k.west);
  \node[note,anchor=north,text=tracerisk] at (26,-15.5) {$n$ keys in one bucket: each operation costs $O(n)$};
\end{scope}
\end{tikzpicture}
\caption{Hash flooding. Typical keys spread over the buckets~(a). Keys chosen by an adversary who can predict the hash share one bucket~(b), so every operation scans a chain of length~$n$.}
\label{fig:hashdos}
\Description{Two stacked panels. In the top panel four keys pass through hash function h and land in four different buckets, one key each, costing constant time. In the bottom panel four attacker-crafted keys pass through the same predictable hash and all land in bucket 1, forming a chain of four entries while the other buckets stay empty, costing linear time.}
\end{figure}
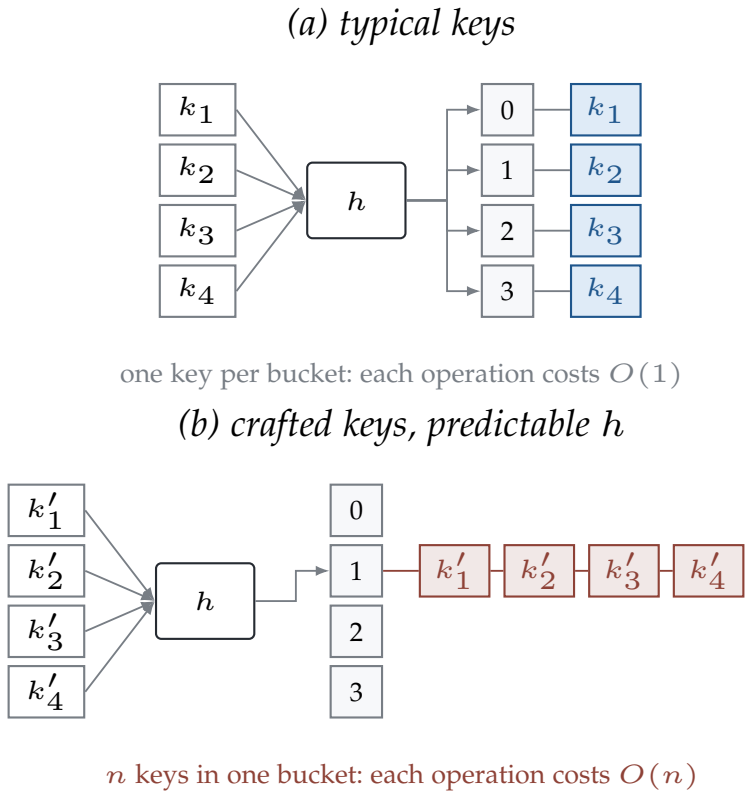

\subhead{Hash flooding.}
Hash-flooding denial of service turns that worst case into an attack. If an adversary can both supply the keys a table stores and predict the hash the table applies, it can craft many distinct keys that share one bucket (Figure~\ref{fig:hashdos}), and so drive the table into that worst case at will, consuming disproportionate CPU time on syntactically valid input~\cite{crosby2003algorithmic}. The standard defense is to make the hash unpredictable, typically by keying it with a per-process random seed, as SipHash does~\cite{aumasson2012siphash}, so an attacker cannot determine offline which keys collide. A hash that always starts from a fixed seed and mixes with fixed constants offers no such protection, since its output depends only on the key and is reproducible by anyone who reads the code.

\subhead{Hash tables in C++.}
The C++ standard exposes these containers through a bucket interface and keeps references valid across rehashing, which makes chained buckets the practical implementation: the linear worst case is what the standard admits, not one library's choice~\cite{wg21_2023_n4950}. A key is placed in bucket $h(k)\bmod m$, where $m$ is the current bucket count; $m$ grows as the table is filled, but \code{reserve} fixes it up front. The hash $h$ is a template parameter defaulting to \code{std::hash<Key>}, and nothing requires it to be randomized: libstdc++ returns integer keys unchanged and hashes strings with MurmurHash2 under a fixed seed, so an attacker can reproduce it from the library source~\cite{libstdcxx_hash}. Other ecosystems closed this gap after the 2011 disclosures~\cite{klink2011efficient}, adding per-process seeding in Python, Ruby, PHP, Perl, and Rust and tree-shaped buckets in Java, while C++ has adopted none of them.

\section{Motivation}
\label{sec:motivation}

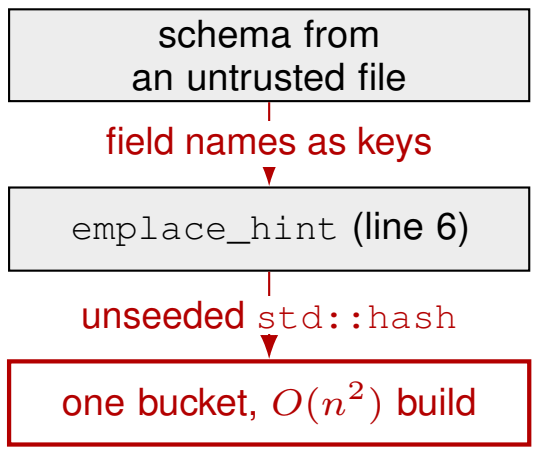
\begin{figure*}[t]
\begin{minipage}[t]{0.64\linewidth}\centering{\small\sffamily\bfseries (a) \texttt{Arrow}'s field-name index}\end{minipage}\hfill
\begin{minipage}[t]{0.34\linewidth}\centering{\small\sffamily\bfseries (b) Exposure path}\end{minipage}\par\vspace{4pt}
\begin{minipage}[c]{0.64\linewidth}
\begin{lstlisting}[style=plaincode]
// arrow/type.cc: build a Schema's index
std::unordered_multimap<std::string_view,int> index;
index.reserve(fields.size());
for (size_t i = 0; i < fields.size(); ++i) {
  auto name = fields[i]->name();
  index.emplace_hint(index.find(name), name, i);
}
// lookups: index.equal_range(name)
// Parquet's default Thrift container-size limit:
kDefaultThriftContainerSizeLimit = 1000*1000;
\end{lstlisting}
\end{minipage}\hfill
\begin{minipage}[c]{0.34\linewidth}
\centering
\begin{tikzpicture}[font=\scriptsize\sffamily,
  box/.style={draw,fill=gray!14,text width=3.3cm,minimum height=0.55cm,align=center,inner sep=2pt},
  bad/.style={draw=red!70!black,text=red!70!black,thick,text width=3.3cm,minimum height=0.55cm,align=center,inner sep=2pt},
  lab/.style={fill=white,inner sep=1pt,text=red!70!black},
  arr/.style={-{Latex[length=1.6mm]},red!70!black}]
\node[box] (a1) at (0,0) {schema from an untrusted file};
\node[box] (a2) at (0,-1.15) {\texttt{emplace\_hint} (line 6)};
\node[bad] (a3) at (0,-2.3) {one bucket, $O(n^2)$ build};
\draw[arr] (a1) -- node[lab]{field names as keys} (a2);
\draw[arr] (a2) -- node[lab]{unseeded \texttt{std::hash}} (a3);
\end{tikzpicture}
\end{minipage}
\caption{\texttt{Arrow}'s schema field-name index. (a) The index hashes field names with the default \code{std::hash}; the \code{find}-hint helps with equal names but not distinct colliding names, while Parquet's default reader limit still admits up to \(10^6\) fields. (b) Field names from an untrusted file become keys, and names chosen to collide under the unseeded hash fill a single bucket.}
\label{fig:motivating-example}
\end{figure*}

\subhead{Hash flooding in \texttt{Arrow}'s schema field-name index.}
We use an example from \texttt{Apache Arrow}~\cite{arrowproject}, a widely used columnar-data library. \tool found that \texttt{Arrow}'s per-schema field-name index is exposed to hash flooding; \revnew{we reported the issue to the maintainers~\cite{arrow51389}.} Whenever a \code{Schema} or \code{StructType} is built, \texttt{Arrow} indexes its fields by name in the map of Figure~\ref{fig:motivating-example}. Four properties make this index exploitable. 
\begin{enumerate}[leftmargin=*]
\item \emph{The hash is predictable.} The index is declared without a hash argument (line~2), so it uses the default \code{std::hash}, which the C++ standard does not require to be randomized and the major standard libraries leave unseeded. 
\item \emph{The keys are attacker-controlled.} The field names come from a schema that \texttt{Arrow} may read from an untrusted Parquet, Arrow-IPC, or Feather file; each name is read at line~5 and inserted as a key at line~6. 
\item \emph{Colliding keys can be constructed.} \texttt{Arrow} reserves the table for the attacker-controlled number of fields (line~3), so the bucket count is fixed before any insertion and no rehashing occurs, making the resulting bucket layout predictable for a known standard-library implementation. For example, libstdc++ assigns keys to bucket \(h(k)\bmod m\), so an attacker can enumerate distinct names offline whose hashes share one residue modulo \(m\). Because \code{std::hash} is unseeded, the same names collide at the victim.
\item \emph{The collisions can accumulate.} Building the index itself imposes no cap on the number of fields, and the \code{find}-hint only helps with equal keys, not distinct keys that collide. For example, Parquet's default Thrift container-size limit still admits up to \(10^6\) fields. Thus, a crafted file can place many distinct field names in one bucket, making index construction quadratic in the number of colliding fields and later lookups through \code{equal\_range} linear in the bucket size.
\end{enumerate}

\subhead{Why existing tools fall short.}
The most relevant prior work both misses this case. Harm-DoS only models a fixed catalog of textbook weak hashes~\cite{weideman2022harmdos}, which excludes \texttt{Arrow}'s default \code{std::hash}, and even for a hash it recognizes it does not check whether attacker keys reach the table or accumulate there. In \texttt{Arrow}, the \code{find}-hint optimizes duplicate-name insertion without preventing distinct colliding names from accumulating, and Parquet's default limit still admits \(10^6\) fields. Performance fuzzers such as SlowFuzz and PerfFuzz instead mutate inputs toward higher execution cost~\cite{petsios2017slowfuzz,lemieux2018perffuzz}, but that cost shows up only once a file's schema already holds thousands of distinct field names sharing one bucket under \code{std::hash}, which syntax-preserving mutation reaches only by, in effect, inverting the hash. Establishing exposure instead means connecting the key source, the hash, and the input limits, and then confirming that collisions actually cost.

\subhead{How \tool detects it.}
\tool addresses these limitations by linking application-level exposure analysis with targeted collision construction. Beyond the hash recognition performed by Harm-DoS, it examines how keys enter and accumulate in the target table. For this field-name index, operation modeling and taint propagation associate schema-derived names with \code{find} and \code{emplace\_hint}, while control-flow analysis identifies repeated insertions without cleanup. Parquet's $10^6$-field limit therefore leaves room for substantial accumulation.
Where SlowFuzz and PerfFuzz rely on cost-guided mutation, \tool uses the concrete hash and bucket layout to construct colliding workloads. It reproduces \code{reserve}, enumerates distinct names with equal \(h(k)\bmod m\), and tests the recovered \code{find}--\code{emplace\_hint} sequence. With $20{,}000$ names in one bucket, the probe measures approximately $670\times$ higher construction time than an equally sized ordinary workload, linking the identified accumulation pattern to measured collision costs.

\section{Approach}
\label{sec:approach}

\subsection{Overview}
\label{sec:approach:overview}

\begin{figure*}[t]
  \centering
  \includegraphics[width=1\linewidth]{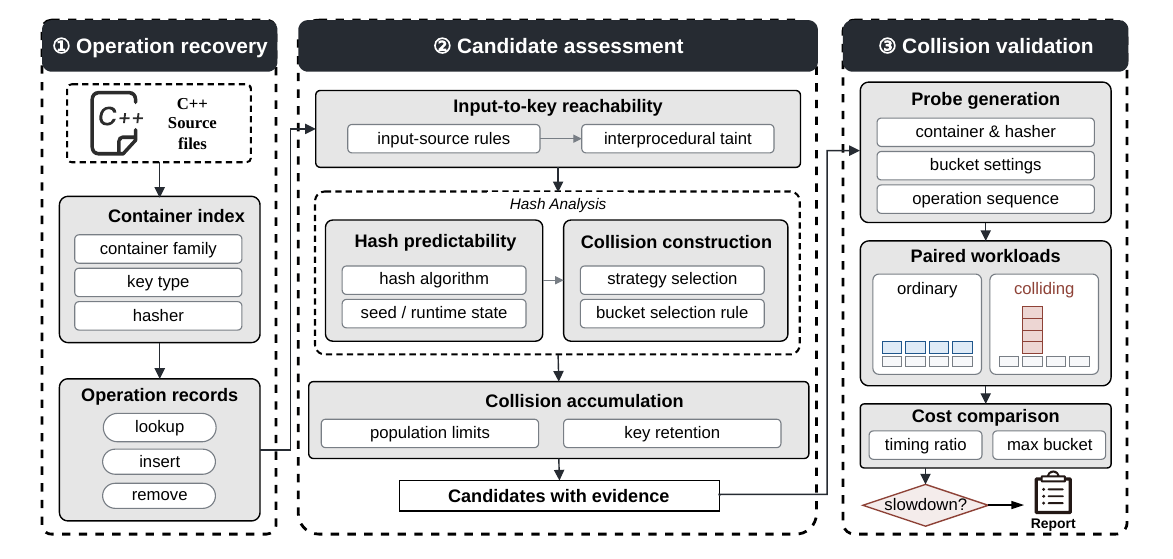}
  \caption{Overview of \tool.}
  \label{fig:framework}
\end{figure*}

Figure~\ref{fig:framework} shows \tool's workflow in three steps; the first two form the candidate-discovery stage. \emph{Operation recovery} builds a container index that records each hash container's family, key type, and hasher, and then recovers the lookups, insertions, and removals performed on these containers together with their keys. \emph{Candidate assessment} then checks whether external input reaches each operation's key, whether the container's hash is predictable, how colliding keys can be constructed, and whether the application allows those keys to accumulate in the container. Operations with supporting evidence become candidates. \emph{Collision validation} turns each supported candidate into a probe that reproduces its container, hasher, bucket settings, and operation sequence. The probe runs ordinary and colliding workloads of equal size, compares their execution time and largest bucket size, and reports a slowdown, together with the candidate's source evidence, when the timing ratio exceeds a threshold.

\subsection{Conditions for Hash Flooding}
\label{sec:approach:dimensions}

Hash-flooding risk depends on how an application turns external input into keys and stores them in a hash table. An attacker seeks to use this path to place many distinct keys in the same bucket and increase the cost of table operations. Assessing whether this is feasible requires examining the attacker's influence over the keys, the ability to predict their hash values and construct collisions, and the application's constraints on retaining those keys. We organize the analysis around four conditions for hash flooding with distinct collision keys prepared before submission.

For a hash-table operation $o=\langle c,k,\mathit{op}\rangle$, let $c$ identify the container, $k$ the key expression, the source-level expression whose value the operation passes to the hasher, and $\mathit{op}$ the operation kind (insertion, lookup, or removal). We examine the following four conditions.

\subhead{Input-to-key reachability.}
This condition asks whether attacker-controlled input can influence $k$ along an execution path, including through transformations and function calls. Influence on a stored value alone does not establish control over the key that the operation hashes. Even influence on a key does not imply that the attacker can choose arbitrary key values; the remaining conditions must account for restrictions imposed by the application.

\subhead{Hash predictability.}
This condition asks whether the attacker can compute the target's hash value $h_c(x)$ for a candidate key value $x$ supplied through the key expression $k$ before submitting it, where $h_c$ is the hash function used by container $c$. It requires reproducing the target's hash algorithm and any parameters that affect its output, such as the seed. If the bucket layout and bucket-selection rule are also known, the attacker can use this hash value to determine which bucket $x$ will enter.

\subhead{Collision constructibility.}
This condition asks whether the attacker can generate a chosen number of different keys that all map to the same bucket. Let $K=\{x_1,\ldots,x_n\}$ contain $n\geq2$ key values that the container treats as different, and let $\beta_{c,\sigma}(x)$ denote the bucket that key value $x$ occupies in container $c$ under state $\sigma$. Here, $\sigma$ describes the table at a particular point in execution, including its bucket count $m_\sigma$ and the keys currently stored. Under the modulo-based bucket selection of libstdc++,
\begin{equation}
  \beta_{c,\sigma}(x)=h_c(x)\bmod m_\sigma .
  \label{eq:bucket}
\end{equation}
The keys in $K$ collide when all of them occupy the same bucket:
\begin{equation}
  \beta_{c,\sigma}(x_1)=\cdots=\beta_{c,\sigma}(x_n).
  \label{eq:collide}
\end{equation} The assessment considers how many such keys can be generated within the available search budget. The bucket layout must also be specified: if the table grows and redistributes its entries, these keys may no longer share a bucket.

\subhead{Collision accumulation.}
This condition requires the generated collision keys to coexist in the target container when the relevant hash-table operation executes. Input validation may reject some keys, a size limit may stop further insertions, and clearing the table may remove keys already inserted.

These conditions guide candidate identification; establishing application-level impact requires further validation of execution costs on the original input path.

\subsection{Modeling Hash-Table Operations}
\label{sec:approach:model}

\tool first finds the hash tables in a program and every place where the program operates on them. For each such operation, it builds a record $o=\langle c,k,\mathit{op}\rangle$ that the later analyses consume: taint analysis asks whether external input reaches $k$, hash analysis examines the hasher of $c$, and accumulation analysis uses $\mathit{op}$ to decide whether the table can grow.

\tool begins by scanning the source for variables whose type is a standard unordered container (\code{unordered\_map}, \code{unordered\_set}, or their multi-key variants), whether they are declared locally, globally, or as class members. Types written through supported aliases or template parameters are resolved to the underlying container. For each container $c$, \tool records three facts:
\begin{itemize}[leftmargin=*, topsep=2pt, itemsep=1pt, parsep=0pt]
  \item \textbf{Container family}: map or set, with unique or multiple keys.
  \item \textbf{Key type $\tau_c$}: the type of the keys, i.e., the input to the hasher.
  \item \textbf{Hasher $h_c$}: the hasher template argument, or \code{std::hash<}$\tau_c$\code{>} by default.
\end{itemize}
These records form a \emph{container index} that maps variable names to container facts.

\tool then visits every method call and subscript expression and keeps those that operate on a collected container. For each one, it looks up the receiver object's name in the container index within the enclosing scope and keeps the call only if (1) the receiver is a collected container and (2) the method or operator has a hash-table model. For example, with \code{m} declared as an \code{unordered\_map} and \code{v} as a \code{vector}, the calls \code{m.find(k)} and \code{m[k]} are kept, whereas \code{v.push\_back(k)} is ignored because \code{v} is not a hash container, and \code{m.size()} is ignored because it hashes no key. Matching relies on declarations: runtime instances created from one declaration are treated as one container, and a container accessed only through an arbitrary pointer alias (e.g., \code{p->find(k)} after \code{p = \&m}) is not matched.

Finally, for each matched call, \tool must determine which argument is actually hashed, because the key is not always the first argument. It therefore uses predefined rules, one for each method of each container family. A rule states two facts: which argument, or which part of an argument, holds the key, and which operation kind $\mathit{op}$ the call performs: a lookup, an insertion, or a removal. Table~\ref{tab:op-rules} lists representative rules; for instance, \code{emplace\_hint} hashes its second argument because the first is only a position hint. In a container with unique keys, an insertion takes effect only when the key is absent, so \tool treats it as possible growth; whether entries accumulate is decided later (Section~\ref{sec:approach:bounds}). Nested calls yield separate records, and \code{erase(it)} is skipped because removing an entry by iterator hashes no key.

\begin{table*}[t]
\centering
\small
\caption{Representative operation rules. Each rule identifies where the call's hashed key is found and which operation kind $\mathit{op}$ it performs. $^\dagger$In containers with unique keys, only when the key is absent; in multi-key containers, always.}
\label{tab:op-rules}
\begin{tabular}{@{}llll@{}}
\toprule
\textbf{Call} & \textbf{Container} & \textbf{Key taken from} & \textbf{Operation kind} \\
\midrule
\code{find(k)}, \code{equal\_range(k)} & any & 1st argument & lookup \\
\code{emplace(k, v)}                   & map & 1st argument & insert$^\dagger$ \\
\code{emplace\_hint(it, k, v)}         & map & 2nd argument & insert$^\dagger$ \\
\code{insert(\{k, v\})}                & map & first element of the pair & insert$^\dagger$ \\
\code{insert(x)}                       & set & the element itself & insert$^\dagger$ \\
\code{c[k]}                            & unique-key map & subscript & insert if absent \\
\code{erase(k)}                        & any & 1st argument & remove if present \\
\code{erase(it)}                       & any & none (not hashed) & skipped \\
\bottomrule
\end{tabular}
\end{table*}

\subsection{Tracing Attacker-Controlled Keys}
\label{sec:approach:taint}

\tool assesses input-to-key reachability by tracing whether external input can influence the key expression $k$ of a recovered operation $o$. It starts from recognized input sources and follows data dependencies through assignments, expressions, and supported function calls, retaining the source identities along the way.

\tool first marks external input with predefined source rules. Each rule names an input API, states where that API places the external data (its return value or a given argument), and records the input category. The default rules cover common C/C++ input APIs in three categories: network reads (e.g., \code{recv}, \code{SSL\_read}), stream and file reads (e.g., \code{read}, \code{fread}, \code{getline}), and environment variables (\code{getenv}). For example, the rule for \code{recv} states that received network data is written into its second argument, the buffer, whereas the rule for \code{getenv} marks its return value. Each matched input call is assigned a source identifier, which is associated with the receiving variables for subsequent propagation.

Starting from the variables marked by the input-source rules, \tool propagates their source identifiers and checks whether they reach the key expression $k$ of each recovered hash-table operation $o$. Forward taint propagation follows assignments, expressions, and argument and return flows at supported direct calls; modeled constant overwrites remove earlier local dependencies. Taint states are merged at control-flow joins, and source provenance is combined across calling contexts. Propagation is repeated until these facts stabilize. For maps, influence on the mapped value alone does not establish influence on the key used for hashing. A length or range check can restrict the keys available for collision construction without eliminating their dependence on external input. When an input-source identifier reaches the key of a recovered operation, \tool records the operation and its input sources as evidence of potential input-to-key reachability. Keys traced only to formal parameters are retained as parameter-derived candidates.

The assignment on line~5 of Figure~\ref{fig:motivating-example} makes \code{name} depend on \code{fields[i]->name()}, and line~6 uses \code{name} for both lookup and insertion. \tool records this dependency on \code{fields} as parameter-derived evidence for both operations.

\subsection{Analyzing Hashing and Collision Strategies}
\label{sec:approach:hash}

After tracing each candidate's key sources, \tool examines how its container hashes those keys. It decides whether the attacker can reproduce the hash values and, if so, selects a strategy for constructing a collision set $K$.

\subhead{Determining hash predictability.}
We write the hasher as
\[
  h_c(x)=H(x;s),
\]
where $H$ is the hash algorithm and $s$ collects every parameter other than the key that affects the output, such as a seed. The hash is predictable if the attacker knows $H$ and can obtain $s$ before submitting keys. \tool resolves $H$ from the hasher's \code{operator()} or, for \code{std::hash}, from the standard-library specialization for $\tau_c$, and classifies $s$ by the origin of its value:
\begin{itemize}[leftmargin=*, topsep=2pt, itemsep=1pt, parsep=0pt]
  \item \textbf{Fixed}: $s$ is empty or consists of compile-time constants, so the hash is predictable. The default \code{std::hash} of libstdc++ belongs here: it applies MurmurHash2 with a fixed seed to strings and the identity function to integers.
  \item \textbf{Runtime-derived}: $s$ is computed from an observable run-time source, such as the current time or the process identifier. \tool treats the hash as predictable, since such values can often be observed or guessed.
  \item \textbf{Randomized}: $s$ is drawn from a random source, such as \code{std::random\_device}. The hash is not predictable, and \tool treats the candidate as mitigated.
\end{itemize}

\subhead{Choosing a collision-construction strategy.}
For a predictable hash, \tool classifies $H$ by how its output depends on the key and selects a construction strategy for each class (Table~\ref{tab:collision-strategies}). Each strategy produces $n$ key values that fit $\tau_c$, are distinct under the container's equality rule, and satisfy Equation~\eqref{eq:collide} with a common target bucket $j$.

\begin{table*}[t]
\centering
\small
\caption{Hash classes and collision-construction strategies. The first three classes yield keys with equal hash values; the last two target one bucket $j$. $R$ is the number of distinct values $h_c$ can return.}
\label{tab:collision-strategies}
\setlength{\tabcolsep}{4pt}
\begin{tabular}{@{}llll@{}}
\toprule
\textbf{Hash class} & \textbf{Example} & \textbf{Behavior} & \textbf{Construction of $K$} \\
\midrule
Key-independent & \code{return 0;}          & ignores the key        & any $n$ distinct keys \\
Length-only     & \code{return k.size();}   & depends only on $|x|$  & $n$ distinct keys of equal length \\
Narrow-range    & \code{return f(k) \% 1024;} & at most $R$ values     & group $N\ge n\cdot R$ keys by hash \\
\midrule
Identity        & \code{std::hash<int>}          & $h_c(x)=x$             & $x_i=x_0+i\cdot m_\sigma$ \\
General         & \code{std::hash<string>} & well mixed & keep keys with $\beta_{c,\sigma}(x)=j$ \\
\bottomrule
\end{tabular}
\end{table*}

\emph{Equal hash values.} The first three classes admit keys with equal hash values, which share a bucket under any bucket count. (i)~A \emph{key-independent} hash returns only constants or ignores its key, so any $n$ distinct keys collide. (ii)~A \emph{length-only} hash maps keys of equal length to the same value, so $n$ distinct keys of one length suffice. (iii)~A \emph{narrow-range} hash ends with a modulo by a constant, a bit mask, or a cast to a narrower integer type, so $h_c$ takes at most $R$ distinct values regardless of its return type: $R=c$ for a modulo by $c$, and $R=2^b$ for a mask or cast that keeps $b$ bits. By the pigeonhole principle, among $N$ enumerated key values some hash value is shared by at least $\lceil N/R\rceil$ of them, which gives
\[
  N\ \ge\ n\cdot R \quad\Longrightarrow\quad \text{at least } n \text{ keys share one hash value.}
\]

\emph{Same bucket.} For the other two classes, distinct keys generally have distinct hash values, so \tool targets bucket $j$ directly, which depends on the bucket count $m_\sigma$. (i)~For integer keys under an \emph{identity} hash, such as the libstdc++ \code{std::hash<int>}, Equation~\eqref{eq:bucket} reduces to $\beta_{c,\sigma}(x)=x\bmod m_\sigma$, so
\[
  x_i=x_0+i\cdot m_\sigma \quad\Longrightarrow\quad \beta_{c,\sigma}(x_i)=x_0\bmod m_\sigma=j .
\]
(ii)~A \emph{general} hash, such as the MurmurHash2-based libstdc++ \code{std::hash<string>}, offers no structure to exploit, so \tool compiles $h_c$ as an oracle and keeps enumerated keys that land in bucket $j$. Under uniform hashing, each key hits bucket $j$ with probability
\[
  \Pr\bigl[\beta_{c,\sigma}(x)=j\bigr]=\frac{1}{m_\sigma},
\]
so collecting $n$ keys takes about $n\cdot m_\sigma$ candidates. Because rehashing changes $m_\sigma$ and can separate keys built for an earlier layout, the probe reproduces the container's layout settings and reads the actual bucket count before applying either of these two strategies.

The field-name index in Figure~\ref{fig:motivating-example} uses the \code{std::string\_view} hash of libstdc++, which has a fixed seed and is a general hash, so \tool compiles that hash as an oracle and searches for distinct field names in one bucket. Its \code{reserve(fields.size())} call fixes $m_\sigma$ before the first insertion, and the probe must repeat it to obtain the same bucket count.

\subsection{Assessing Collision Accumulation}
\label{sec:approach:bounds}

After selecting a collision strategy, \tool assesses whether the application lets the keys of $K$ coexist in container $c$ when operation $o$ executes, that is, whether all of them can be present in the table state $\sigma$ at that point. Two factors decide this: how many entries the application admits, and whether entries are removed before they can accumulate.

\subhead{Assessing population limits.}
\tool collects the checks and loops that may bound the entries of $c$; Table~\ref{tab:limits} lists the kinds it recognizes. A check bounds $o$ only if it actually guards the operation: its condition must lie on every path from the function entry to $o$, and only its accepting branch may reach $o$. When testing reachability, \tool ignores loop back edges, so a check executed in an earlier iteration is not mistaken for a guard of the current one. The position of a check therefore determines its scope: a check on \code{items.size()} placed once before an insertion loop bounds the input sequence, whereas a check on \code{m.size()} placed before each insertion bounds the entries of \code{m} itself.

\begin{table*}[t]
\centering
\small
\caption{Limits recognized by \tool. \code{L} denotes the limit written in the code.}
\label{tab:limits}
\begin{tabular}{@{}lll@{}}
\toprule
\textbf{Kind} & \textbf{Example} & \textbf{What it bounds} \\
\midrule
Container-size check & \code{if (m.size() >= L) break;}        & entries of \code{m} \\
Eviction             & \code{if (m.size() >= L) m.erase(...);} & entries retained in \code{m} \\
Input-size check     & \code{if (items.size() > L) return;}    & items processed \\
Loop count           & \code{for (i = 0; i < L; ++i)}          & executions of $o$ \\
Reservation          & \code{m.reserve(L);}                    & bucket layout only \\
\bottomrule
\end{tabular}
\end{table*}

Only a container-size check or an eviction bounds the entries of $c$ directly. An input-size check or a loop count bounds the data processed or the executions of $o$; turning it into a bound on entries requires the initial contents of $c$, the entries added per item, and any other insertion site that fills the same container, so \tool records each limit together with the quantity it checks and its scope. A reservation or load-factor setting fixes the bucket layout but admits any number of entries. When the applicable limits bound the entries of $c$ that coexist within one input scope by $U$, a useful collision set must satisfy $|K|\le U$, which also caps the workload size used during validation.

\subhead{Assessing key retention.}
Even without a size limit, keys cannot accumulate if they are removed too early. The storage class of $c$ determines how long its entries live: a local container is destroyed when its function returns, so keys accumulate only while one input is processed, whereas a member, global, or static local container keeps its entries across inputs, so keys supplied by successive requests accumulate. Cleanup determines whether entries are removed in the meantime. \tool associates \code{clear} and \code{erase(k)} calls with $c$ and checks whether they occur on every path from $o$ to the function exit. Only cleanup between insertions limits accumulation; a \code{clear} after an insertion loop comes too late, since all keys inserted by the loop coexist while it runs.

\subsection{Measuring Collision Costs}
\label{sec:approach:dynamic}

For each candidate that satisfies the four conditions, \tool measures what collisions actually cost. It runs an ordinary and a colliding workload under the same test configuration and compares their execution time and bucket concentration.

\tool first generates a self-contained test program, called a \emph{probe}, that reproduces only the parts of the application relevant to the candidate: the container type, its hashing and equality behavior, its initial contents and bucket settings, and the operation sequence around $o$. The probe hashes keys with a local reproduction $\hat h$ of $h_c$ for key type $\tau_c$.

Within the probe, \tool prepares two key sets of the same size $n$, with $n\le U$ when a population bound $U$ exists: an ordinary set $K_{\mathrm{ord}}$ of distinct keys that spread across buckets, and a collision set $K_{\mathrm{col}}$ built with the selected strategy from Section~\ref{sec:approach:hash}, using $\hat h$ and, when needed, the probe's bucket count. Both sets fit $\tau_c$ and are distinct under the container's equality rule, so the two workloads differ only in whether their keys collide. For failed-lookup tests, \tool also selects absent query keys that map to the tested bucket. Keys are constructed before timing starts, so the measurement covers only the table operations.

Algorithm~\ref{alg:probe} then runs the operation sequence once with each key set, each time on a fresh container with the same configuration in the same binary. Let $t_{\mathrm{ord}}$ and $t_{\mathrm{col}}$ be the two execution times. The probe reports the slowdown ratio and the largest bucket size of the colliding workload,
\begin{align*}
  r&=\frac{t_{\mathrm{col}}}{t_{\mathrm{ord}}},\\
  L_{\max}&=\text{number of entries in the fullest bucket}\\
           &\phantom{{}={}}\text{after the colliding run},
\end{align*}
and flags a slowdown when $r\ge\theta$ for a threshold $\theta>1$. When several phases are measured, such as table construction and failed lookups, the largest ratio is reported.

\begin{algorithm}[t]
\caption{\textsc{Measure}: comparing ordinary and colliding workloads}
\label{alg:probe}
\begin{algorithmic}[1]
\REQUIRE probe configuration and operation sequence, collision strategy,
reproduced hash $\hat h$, size $n$, ratio threshold $\theta$
\ENSURE slowdown ratio $r$, largest bucket size $L_{\max}$, and whether $r\ge\theta$
\STATE $K_{\mathrm{ord}}\gets n$ ordinary distinct keys
\STATE $K_{\mathrm{col}}\gets$ construct $n$ distinct keys using the selected strategy
with $\hat h$ and the required layout information
\FOR{$a\in\{\mathrm{ord},\mathrm{col}\}$}
  \STATE create a fresh container with the probe configuration
  \STATE $t_a\gets$ time to execute the operation sequence with $K_a$
  \IF{$a=\mathrm{col}$}
    \STATE $L_{\max}\gets$ largest bucket size after the measured sequence
  \ENDIF
\ENDFOR
\STATE $r\gets t_{\mathrm{col}}/t_{\mathrm{ord}}$
\STATE \textbf{return} $\langle r,L_{\max},r\ge\theta\rangle$
\end{algorithmic}
\end{algorithm}

The two metrics complement each other: a large $L_{\max}$ confirms that the keys concentrated, while $r$ shows what the concentration costs. They can also diverge. Under a key-independent hash, ordinary keys concentrate as well, so both workloads are slow and $r$ stays small, and $L_{\max}$ reflects only the final state, which rehashing or removal may have changed during the run. \rev{Section~\ref{sec:discussion} discusses the scope of these measurements.}

For example, the probe for \texttt{Arrow}'s field-name index creates an \code{unordered\_multimap} with \code{std::string\_view} keys and repeats \code{reserve(fields.size())}. It then constructs distinct field names that share a bucket under the resulting layout, inserts ordinary and colliding names with the original \code{find} followed by \code{emplace\_hint}, and compares the index-construction times and bucket concentration.

\section{Evaluation}
\label{sec:evaluation}

We evaluate \tool through three research questions:
\begin{itemize}[leftmargin=*]
  \item \textbf{RQ1: How effective is \tool at discovering real-world \hashdos vulnerabilities?}
  \item \textbf{RQ2: How does \tool compare with existing tools?}
  \item \textbf{RQ3: How do \tool's main components contribute to its effectiveness?}
\end{itemize}

\subsection{Datasets}
\label{sec:eval:datasets}

\begin{table}[t]
\centering
\caption{Real-world projects.}
\label{tab:real-world-projects}
\footnotesize
\setlength{\tabcolsep}{1.5pt}
\renewcommand{\arraystretch}{1.12}
\begin{tabular*}{\linewidth}{@{}l@{\extracolsep{\fill}\hspace{3pt}}lrr@{}}
\toprule
\textbf{Project} & \textbf{Category} & \textbf{LOC} & \textbf{Stars} \\
\midrule
\texttt{cinatra}~\cite{cinatraproject} & HTTP fwk. & 147,140 & 2,180 \\
\texttt{yalantinglibs}~\cite{yalantinglibsproject} & C++ libs. & 246,426 & 2,181 \\
\texttt{Crow}~\cite{crowproject} & HTTP fwk. & 17,280 & 4,983 \\
\texttt{PikiwiDB}~\cite{pikiwidbproject} & Key--value & 192,551 & 6,128 \\
\texttt{DarkflameServer}~\cite{darkflameserverproject} & Game & 331,916 & 755 \\
\texttt{Apache Kvrocks}~\cite{kvrocksproject} & Key--value & 75,332 & 4,435 \\
\texttt{Tendis}~\cite{tendisproject} & Key--value & 94,800 & 3,159 \\
\texttt{MNN}~\cite{mnnproject} & Inference & 2,544,105 & 16,127 \\
\texttt{drogon}~\cite{drogonproject} & HTTP fwk. & 81,084 & 14,293 \\
\texttt{lithium}~\cite{lithiumproject} & HTTP fwk. & 40,103 & 1,409 \\
\texttt{cpp-httplib}~\cite{cpphttplibproject} & HTTP lib. & 63,436 & 16,851 \\
\texttt{reSIProcate}~\cite{resiprocateproject} & SIP lib. & 1,107,179 & 794 \\
\texttt{Seastar}~\cite{seastarproject} & Server fwk. & 108,661 & 9,372 \\
\texttt{Assimp}~\cite{assimpproject} & 3D import & 358,523 & 13,215 \\
\texttt{Apache Arrow}~\cite{arrowproject} & Data proc. & 680,828 & 17,141 \\
\bottomrule
\end{tabular*}
\end{table}

\begin{table}[t]
\centering
\caption{Case families in \bench.}
\label{tab:bench-composition}
\footnotesize
\setlength{\tabcolsep}{2pt}
\renewcommand{\arraystretch}{1.109}
\begin{tabularx}{\linewidth}{@{}l>{\raggedright\arraybackslash}Xr@{}}
\toprule
\textbf{Feature} & \textbf{Case IDs} & \textbf{No.} \\
\midrule
\multicolumn{2}{@{}l}{\textit{Exploitable cases}} & 33 \\
Default hash & P01, P03--P06, P22--P26, P33 & 11 \\
Textbook hash & P07--P09, P27--P28 & 5 \\
Custom hash & P10--P13 & 4 \\
Integer identity & P02, P14--P15, P29 & 4 \\
C++ syntax & P16--P19, P30 & 5 \\
Indirect key flow & P20--P21, P31--P32 & 4 \\
\midrule
\multicolumn{2}{@{}l}{\textit{Safe cases}} & 17 \\
Key source & N01, N03, N07, N09, N14, N16 & 6 \\
Randomized hash & N02, N12 & 2 \\
Key constraints & N06, N11, N17 & 3 \\
Growth bounds & N04--N05, N08, N10, N13, N15 & 6 \\
\bottomrule
\end{tabularx}
\end{table}

\subsubsection{Real-World Projects}
\label{sec:eval:projects}

To assess \tool's ability to discover \hashdos vulnerabilities in real-world software, we study 15 open-source C++ projects covering networking, storage, gaming, file processing, and machine-learning inference. They include HTTP frameworks and libraries such as \texttt{Crow} and \texttt{cpp-httplib}, key--value stores such as \texttt{Apache Kvrocks} and \texttt{Tendis}, SIP libraries and game servers, file-processing libraries such as \texttt{Assimp} and \texttt{Apache Arrow}, and the inference engine \texttt{MNN}. These projects use hash tables to organize request fields, session identifiers, subscription names, and metadata derived from external inputs. They cover both temporary tables populated during parsing and persistent tables that retain entries across requests, allowing us to examine different input constraints and accumulation patterns. Table~\ref{tab:real-world-projects} lists their categories, C/C++ code sizes, and GitHub stars.

\subsubsection{\bench}
\label{sec:eval:benchmark}

As it is impractical to identify all \hashdos vulnerabilities in real-world projects, we constructed \bench, a dataset of 50 self-contained C++ programs with known labels for measuring precision and recall. Each program is distilled from a real hash-table usage pattern and contains a single container, key source, and operation sequence. 33 are exploitable and 17 are safe, with labels fixed by an independent collision oracle: a case is exploitable only when the oracle produces an input that drives the target table to a denial-of-service-scale bucket. \bench spans the standard unordered containers, string, string-view, and integer keys, and hash behaviors from the default \code{std::hash} through textbook weak, fixed-seed custom, and randomized hashes; every case ships as source, a binary, and a fuzz driver so all baselines run on it. Table~\ref{tab:bench-composition} groups the cases by their primary test feature; P and N denote exploitable and safe cases, respectively.

\subsection{Baselines}
\label{sec:eval:baselines}

We compare \tool with four baselines that identify weak hashes or search for costly inputs: Harm-DoS, SlowFuzz, PerfFuzz, and Singularity.

\begin{itemize}[leftmargin=*]
\item \textbf{Harm-DoS}~\cite{weideman2022harmdos} matches binary functions against models of known weak hash algorithms, checks their input--output behavior, and flags them as potential sources of hash-flooding risk.

\item \textbf{SlowFuzz}~\cite{petsios2017slowfuzz} mutates inputs and favors those that increase aggregate execution cost; collisions add insertion and lookup work, which guides the search toward costlier collisions.

\item \textbf{PerfFuzz}~\cite{lemieux2018perffuzz} retains inputs that increase execution counts at individual control-flow locations, which can steer the search toward repeated execution of collision-handling loops.

\item \textbf{Singularity}~\cite{wei2018singularity} synthesizes input patterns that increase execution cost to expose worst-case complexity; we use its generated inputs to exercise the same target operations.
\end{itemize}

\subsection{Implementation and Setup}
\label{sec:eval:setup}

Experiments run on a server with two AMD EPYC 9654 processors (192 cores), 1\,TiB of RAM, and Ubuntu 22.04.5. \tool is implemented in Python and uses Tree-sitter to parse C/C++ source code, combining source analysis with automatically generated C++ probes to identify candidate hash tables and measure collision-induced overhead. Harm-DoS analyzes compiled binaries. SlowFuzz, PerfFuzz, and Singularity each run ten independent 24\,h searches per benchmark case and per tested real-project target; Singularity is guided by execution-time feedback. We count a case or target as detected by a tool if at least one of its ten runs produces a collision workload.

\begin{table*}[t]
\centering
\footnotesize
\setlength{\tabcolsep}{3.5pt}
\caption{\hashdos findings discovered by \tool on 15 C++ projects. \textbf{Tables} counts the affected hash tables; \textbf{Pattern} marks the dominant error (L: predictable hashing with repeated lookup; M: input-limit mismatch; A: persistent accumulation); \textbf{HashDoS scenario} describes the relevant application activity; \textbf{Issue id} identifies the GitHub issue report.}
\label{tab:real-world-candidates}
\renewcommand{\arraystretch}{1.0}
\begin{tabularx}{\linewidth}{lcc>{\raggedright\arraybackslash}Xll}
\toprule
\textbf{Project} & \textbf{Tables} & \textbf{Pattern} & \textbf{HashDoS scenario} & \textbf{Issue id} & \textbf{Status} \\
\midrule
\texttt{cinatra} & 3 & L & Request parsing & \#750 & Fixed \\
 & 1 & A & Session-state accumulation & \#752 & Fixed \\
\rowcolor[gray]{0.94}
\texttt{yalantinglibs} & 3 & L & Request parsing & \#1220 & Fixed \\
\rowcolor[gray]{0.94}
 & 1 & A & Session-state accumulation & \#1224 & \rev{Fixed} \\
\texttt{Crow} & 5 & L & Header/part-name parsing & \#1239 & Fixed \\
\rowcolor[gray]{0.94}
\texttt{PikiwiDB} & 1 & A & WATCH-state accumulation & \#3294 & Reported \\
\texttt{DarkflameServer} & 1 & L & AMF decoding & \#2035 & \rev{Fixed} \\
\rowcolor[gray]{0.94}
\texttt{Apache Kvrocks} & 4 & L & Command-local field indexing & \#3619 & \rev{Confirmed} \\
\texttt{Tendis} & 4 & A & Subscription-state accumulation & \#479 & Reported \\
\rowcolor[gray]{0.94}
\texttt{MNN} & 1 & L & Model tensor-name indexing & \#4901 & Confirmed \\
\texttt{drogon} & 1 & A & Session-state accumulation & \#2593 & \rev{Fixed} \\
 & 1 & A & Topic indexing & \#2602 & Fixed \\
\rowcolor[gray]{0.94}
\texttt{lithium} & 1 & A & Session-state accumulation & \#138 & Reported \\
\texttt{cpp-httplib} & 1 & M & Trailer-name parsing & \#2583 & Fixed \\
\rowcolor[gray]{0.94}
\texttt{reSIProcate} & 3 & M & SDP/XML/PIDF name indexing & \#488 & \rev{Fixed} \\
\texttt{Seastar} & 6 & L,\,M & HTTP request parsing & \#3695 & \rev{Fixed} \\
\rowcolor[gray]{0.94}
\texttt{Assimp} & 2 & L & FBX name indexing & \#6871 & Confirmed \\
\texttt{Apache Arrow} & 3 & L & Schema field-name indexing & \#51389 & \revnew{Confirmed} \\
\midrule
\textbf{Total} & \textbf{42} & & & & \\
\bottomrule
\end{tabularx}
\end{table*}

\subsection{RQ1: Discovery in Real-World Projects}
\label{sec:eval:rq1}

To evaluate how effectively \tool discovers \hashdos in real-world C++ software, we ran it on the 15 projects of Table~\ref{tab:real-world-projects} and inspected the hash tables it flagged. \tool reported risks in 42 tables (Table~\ref{tab:real-world-candidates}), which we disclosed to the maintainers: \revnew{26} have been fixed, \revnew{10} more confirmed, and the remaining \rev{6} are still under review.
The \hashdos risks identified by \tool arise from three recurring design errors: predictable hashing with repeated lookup, input-limit mismatch, and persistent accumulation (marked L, M, and A in Table~\ref{tab:real-world-candidates}).

\subhead{Predictable hashing with repeated lookup.}
When attacker-controlled names enter a table with predictable hash behavior, repeated operations on one collision bucket accumulate work as the bucket grows. Figure~\ref{fig:rq1-patterns}(a) shows \texttt{Apache Arrow} looking up every field name and then inserting it into the same index; with distinct names sharing one bucket, the nested \code{find(name)} scans an increasingly long chain before each insertion, making index construction quadratic. The same pattern appears in \texttt{Seastar}, whose deterministic hash wrappers process request-header, query, trailer, and chunk-extension names.

\subhead{Input-limit mismatch.}
A limit is ineffective against accumulation when it constrains a syntactic unit rather than the number of keys that reach the table. \texttt{cpp-httplib} limits the number of header lines, but combines repeated \texttt{Trailer} fields and splits each value into many names before the insertion in Figure~\ref{fig:rq1-patterns}(b), so the entries in \code{declared\_trailers} can greatly exceed the header-count limit. A similar mismatch occurs in \texttt{Seastar}, where the content-length setting bounds body data rather than the request metadata stored in hash tables.

\subhead{Persistent accumulation.}
When a container outlives one input or command, attacker-controlled keys can accumulate even if each individual input is bounded. Figure~\ref{fig:rq1-patterns}(c) shows \texttt{Tendis} inserting each channel into both a per-session set and a server-wide index; distinct names accumulate across commands, and updates to the shared index hold \code{\_mutex\_pubsubChannels}, extending collision-induced work to other clients waiting for that lock.

Across these cases, the central mistake is a mismatch among the hash function, the quantity bounded by input checks, and the lifetime of the populated container.

\begin{answerBox}
\textbf{Answer to RQ1.} \tool is effective at discovering \hashdos in real-world C++ projects. Across the 15 projects, it uncovers risks in 42 hash tables, of which maintainers have already fixed \revnew{26} and confirmed \revnew{10} more.
\end{answerBox}

\begin{figure*}[t]
  \centering
  \begin{minipage}[t]{.32\linewidth}
    \centering\small\textbf{(a) Repeated lookup}\par
    \scriptsize\texttt{Apache Arrow}\par\vspace{2pt}
    \begin{lstlisting}[style=figurecode,language=C++,numbers=none,basicstyle=\ttfamily\scriptsize,xleftmargin=0pt]
const std::string_view name =
    fields[i]->name();
name_to_index.emplace_hint(
    name_to_index.find(name),
    name, static_cast<int>(i));
\end{lstlisting}
  \end{minipage}\hfill
  \begin{minipage}[t]{.32\linewidth}
    \centering\small\textbf{(b) Input-limit mismatch}\par
    \scriptsize\texttt{cpp-httplib}\par\vspace{2pt}
    \begin{lstlisting}[style=figurecode,language=C++,numbers=none,basicstyle=\ttfamily\scriptsize,xleftmargin=0pt]
std::string key(b, e);
if (prohibited_trailers
        .find(key) ==
    prohibited_trailers.end()) {
  declared_trailers.insert(key);
}
\end{lstlisting}
  \end{minipage}\hfill
  \begin{minipage}[t]{.32\linewidth}
    \centering\small\textbf{(c) Persistent accumulation}\par
    \scriptsize\texttt{Tendis}\par\vspace{2pt}
    \begin{lstlisting}[style=figurecode,language=C++,numbers=none,basicstyle=\ttfamily\scriptsize,xleftmargin=0pt]
_subscribeChannels.emplace(
    channel);
std::lock_guard<std::mutex> lk(
    _mutex_pubsubChannels);
_pubsubChannels[channel].emplace(
    sessId, sess);
\end{lstlisting}
  \end{minipage}
  \caption{Representative \hashdos cases identified by \tool in real-world projects.}
  \label{fig:rq1-patterns}
\end{figure*}

\subsection{RQ2: Comparison with Existing Tools}
\label{sec:eval:rq2}

We compare \tool with Harm-DoS, SlowFuzz, PerfFuzz, and Singularity on \bench and on tested operations in the 15 real-world projects (Tables~\ref{tab:real-world-comparison} and~\ref{tab:bench-results}).

\subsubsection{Real-world projects}
Table~\ref{tab:real-world-comparison} summarizes the results across 15 projects. \tool reports 42 candidate tables, Harm-DoS matches no target hashers, and SlowFuzz, PerfFuzz, and Singularity produce collision signals on 3, 4, and 1 tested targets, respectively.

\begin{figure}[t]
\centering
{\footnotesize\textcolor{green!55!black}{\ding{51}}~Recognized (textbook DJB)}\par
\begin{minipage}{0.55\linewidth}
\begin{lstlisting}[style=figurecode,language=C++,numbers=none,basicstyle=\ttfamily\scriptsize,xleftmargin=0pt]
uint32_t h = 5381;
for (char c : key)
  h = 33*h + c;
\end{lstlisting}
\end{minipage}
\vspace{1pt}\hrule\vspace{2pt}
{\footnotesize\textcolor{red!70!black}{\ding{55}}~Not recognized (\code{std::hash})}\par
\begin{minipage}{0.68\linewidth}
\begin{lstlisting}[style=figurecode,language=C++,numbers=none,basicstyle=\ttfamily\scriptsize,xleftmargin=0pt]
unordered_set<string> s;
s.insert(field);
\end{lstlisting}
\end{minipage}
\caption{Harm-DoS matches textbook hashes (top) but not default \code{std::hash} (bottom).}
\label{fig:harmdos}
\end{figure}

\subhead{Harm-DoS.}
Harm-DoS recognizes known hash algorithms using binary models of loop structure, memory accesses, and characteristic constants and instructions. Figure~\ref{fig:harmdos} illustrates this dependence: the DJB recurrence $h=33h+c$ matches a supported algorithm, whereas the evaluated libstdc++ implementation of \code{std::hash<string>} uses fixed-seed MurmurHash2, for which Harm-DoS has no model. Project-specific hashers, including \texttt{Crow}'s \code{hash\_combine} and \texttt{cpp-httplib}'s case-insensitive hash, likewise produced no match to the supported patterns. Predictability alone does not satisfy these recognition criteria: a hasher can permit collision accumulation without matching a modeled algorithm. This gap in model coverage explains the observed absence of target-hasher matches.

\subhead{SlowFuzz and PerfFuzz.}
SlowFuzz detects \hashdos-related collisions in 3 of the 15 tested targets (\texttt{drogon}, \texttt{Arrow}, and \texttt{cpp-httplib}), while PerfFuzz detects them in 4 (\texttt{cinatra}, \texttt{DarkflameServer}, \texttt{Seastar}, and \texttt{cpp-httplib}). Their execution feedback can guide the search toward collisions when collision-handling work increases the measured cost: SlowFuzz rewards aggregate execution cost, whereas PerfFuzz rewards execution counts at individual locations~\cite{petsios2017slowfuzz,lemieux2018perffuzz}. However, neither objective directly guides the construction of distinct keys sharing a bucket. Mutations may increase unrelated processing costs or break existing collisions, and well-mixed string hashes provide no reliable relationship between small key changes and bucket assignments. This indirect feedback limits their ability to preserve and extend collision sets within a fixed search budget.

\subhead{Singularity.}
Singularity detects \hashdos-related collisions in 1 of the 15 targets (\texttt{PikiwiDB}). It uses genetic programming to synthesize input patterns guided by execution cost~\cite{wei2018singularity}, allowing collision-induced overhead to guide pattern selection. However, regular string patterns need not produce distinct keys sharing a bucket, and the cost objective enforces neither key distinctness nor bucket concentration. In \texttt{cpp-httplib}, several best-scoring patterns repeatedly generated the same name. Thus, optimizing pattern cost does not necessarily enlarge collision sets, limiting the search's ability to expose collision-driven performance degradation.

\begin{table}[t]
\centering
\caption{Results on 15 real-world projects.}
\label{tab:real-world-comparison}
\footnotesize
\setlength{\tabcolsep}{3pt}
\begin{tabularx}{\linewidth}{@{}lc>{\raggedright\arraybackslash}X@{}}
\toprule
\textbf{Tool} & \textbf{Count} & \textbf{Projects} \\
\midrule
\tool       & 42 & All 15 projects \\
Harm-DoS    & 0  & \textemdash \\
SlowFuzz    & 3  & \texttt{drogon}, \texttt{Arrow}, \texttt{cpp-httplib} \\
PerfFuzz    & 4  & \texttt{cinatra}, \texttt{DarkflameServer}, \texttt{Seastar}, \texttt{cpp-httplib} \\
Singularity & 1  & \texttt{PikiwiDB} \\
\bottomrule
\end{tabularx}
\end{table}

\begin{table}[t]
\centering
\caption{Results on \bench.}
\label{tab:bench-results}
\footnotesize
\setlength{\tabcolsep}{1.7pt}
\renewcommand{\arraystretch}{1.2}
\begin{tabular*}{\linewidth}{@{}l@{\extracolsep{\fill}}rrrrrrr@{}}
\toprule
\textbf{Tool} & \textbf{TP} & \textbf{FP} & \textbf{FN} & \textbf{TN} & \textbf{Prec.} & \textbf{Rec.} & \textbf{$F_1$} \\
\midrule
\tool       & 33 & 6 & 0 & 11 & 0.85 & 1.00 & 0.92 \\
Harm-DoS    & 6  & 1 & 27 & 16 & 0.86 & 0.18 & 0.30 \\
SlowFuzz    & 12 & 1 & 21 & 16 & 0.92 & 0.36 & 0.52 \\
PerfFuzz    & 2  & 0 & 31 & 17 & 1.00 & 0.06 & 0.11 \\
Singularity & 3  & 0 & 30 & 17 & 1.00 & 0.09 & 0.17 \\
\bottomrule
\end{tabular*}
\end{table}

\subsubsection{Results on \bench}
Table~\ref{tab:bench-results} summarizes results on 50 \bench cases. Among the 33 exploitable cases, \tool reports all 33 and Harm-DoS reports 6, while SlowFuzz, PerfFuzz, and Singularity detect \hashdos-related collisions in 12, 2, and 3 cases, respectively.

\tool achieves 0.85 precision, 1.00 recall, and the highest $F_1$ (0.92). It distinguishes the attacker-key DJB case P07 from its safe internal-key counterpart N07, despite their shared hash algorithm. Its six false positives include N06, whose single-byte keys bound the key space, and N08, whose byte budget bounds table growth; these cases require reasoning about key domains and input limits beyond the current analysis.

The four baselines achieve higher precision (0.86--1.00) but lower recall (0.06--0.36). Harm-DoS reports both P07 and N07 because it recognizes their DJB hash without distinguishing key provenance. SlowFuzz finds collisions in the SDBM case P08, whereas PerfFuzz misses it and detects only the integer-identity cases P14 and P15. Singularity also succeeds only on integer-identity cases (P02, P14, and P15), where hashing preserves numerical key structure. All three searches miss the default string-hash case P01, contrasting their successes on simpler hash structures. SlowFuzz additionally flags N03, whose internally generated random keys can collide without attacker control.

\begin{answerBox}
\textbf{Answer to RQ2.} On real-world projects, \tool outperforms the baselines in project coverage. On \bench, \tool achieves the highest recall and $F_1$, while the baselines achieve higher precision but miss more exploitable cases.
\end{answerBox}

\subsection{RQ3: Component Contribution}
\label{sec:eval:rq3}

This section measures the contribution of each component by ablating it while keeping the rest of \tool unchanged. We remove member/global container recovery and each of the four conditions in Section~\ref{sec:approach:dimensions}: input-to-key reachability, hash predictability, collision constructibility, and collision accumulation. Table~\ref{tab:ablation} reports the results on \bench.

\begin{table}[t]
\centering
\small
\setlength{\tabcolsep}{2pt}
\caption{Ablation on \bench (33 exploitable, 17 safe cases).}
\label{tab:ablation}
\begin{tabular*}{\linewidth}{@{}l@{\extracolsep{\fill}}rrrrrr@{}}
\toprule
\textbf{Configuration} & \textbf{TP} & \textbf{FP} & \textbf{FN} & \textbf{TN} & \textbf{Precision} & \textbf{Recall} \\
\midrule
Full \tool                       & 33 &  6 & 0 & 11 & \textbf{0.85} & \textbf{1.00} \\
\;-- member/global recovery      & 24 &  5 & 9 & 12 & 0.83 & 0.73 \\
\;-- input-to-key reachability   & 33 & 10 & 0 &  7 & 0.77 & 1.00 \\
\;-- hash predictability         & 33 &  7 & 0 &  10 & 0.83 & 1.00 \\
\;-- collision constructibility  & 33 & 8 & 0 &  9 & 0.80 & 1.00 \\
\;-- collision accumulation      & 33 & 10 & 0 &  7 & 0.77 & 1.00 \\
\bottomrule
\end{tabular*}
\end{table}

\subhead{Member/global container recovery.}
Operation recovery must associate each hash-table call with its container, including tables stored as class members or globals. Without this component, those operations cannot enter the subsequent key and hash analyses. Disabling it reduces TP from 33 to 24 (recall 1.00 to 0.73) and FP from six to five; the nine missed exploitable cases and the disappearing false positive all access such nonlocal containers.

\subhead{Input-to-key reachability.}
This analysis traces external data to each operation's hashed key, distinguishing key control from influence on other program values. Removing it raises FP from six to ten (precision 0.85 to 0.77), while TP remains 33. In the four newly reported safe cases, keys come from internal data; without this distinction, predictable hashing and table growth appear to form an attacker-controlled path.

\subhead{Hash predictability.}
This check determines whether an attacker can compute the hasher's output for candidate keys before submitting them, accounting for seeds. Removing it raises FP from six to seven (precision 0.85 to 0.83), while TP remains 33. The newly reported safe case uses a random per-process seed, which prevents offline collision precomputation but is ignored by the ablation.

\subhead{Collision constructibility.}
This condition asks whether distinct keys can be generated for the same bucket. Removing it raises FP from six to eight (precision 0.85 to 0.80), while TP remains 33. In the two newly reported safe cases, the other conditions hold but colliding keys cannot be constructed for the table's hash and bucket layout; without this check, they are reported as candidates.

\subhead{Collision accumulation.}
This check relates input limits and cleanup to the operation to determine whether enough colliding keys can coexist when it executes. Removing it raises FP from six to ten (precision 0.85 to 0.77), while TP remains 33. In the four newly reported safe cases, a size cap, a per-key erase, or a small bounded loop prevents this accumulation; the ablation reports them because it ignores these limits.

\begin{answerBox}
\textbf{Answer to RQ3.} The five components play complementary roles: member/global container recovery exposes otherwise missed operations; reachability, hash predictability, collision constructibility, and accumulation checks exclude infeasible candidates, with constructibility also supplying concentrated collision workloads for validation.
\end{answerBox}
\section{Discussion}
\label{sec:discussion}

\subhead{Coverage of application semantics.}
\tool's coverage depends on the input sources, container operations, and data dependencies that its source analysis models. Unsupported containers or indirect accesses, such as operations through unresolved pointer aliases, may leave relevant tables unanalyzed. \rev{Calls that are not resolved to a named function, such as calls through function pointers, are likewise not followed, so key flows that cross them are missed; resolving indirect calls precisely remains an active research problem even for dedicated analyses~\cite{li2025kallgraph}.} Conversely, application-specific constraints can make a reported candidate infeasible even when the modeled evidence suggests exposure. The false positives on \bench include cases where a restricted key domain or a byte budget limits accumulation beyond what the current analysis establishes. These limitations affect candidate coverage and precision. The accompanying source evidence makes the basis of a finding available for review, while richer models of key constraints and data flow offer directions for improving the analysis.

\subhead{Scope of collision validation.}
The analysis considers distinct collision keys prepared before submission, and its measurements characterize the hash behavior, container configuration, and workload sizes used in testing. A measured slowdown establishes collision costs under those conditions; its effect on service availability also depends on the application's original input path and deployment controls. Accordingly, the method combines source evidence with performance measurements and distinguishes candidate discovery from validation of application-level impact. This distinction also matters when a hash implementation or container configuration changes, since the earlier workload may no longer produce the same collisions. A single timing ratio likewise does not establish an asymptotic growth rate, which requires measurements across workload sizes.

% \subhead{Generality of the evaluation.}
% The real-world projects and \bench cover several application domains and hash-table usage patterns, but they do not establish effectiveness across all C++ software. \bench provides labeled cases for measuring precision and recall, while the real-world study demonstrates practical discoveries. Baseline comparisons additionally depend on the reported models, search budgets, and harnesses. In particular, the real-project baseline tests exercise selected operations rather than every reported table, and instrumentation coverage varies across libraries, as described in Section~\ref{sec:eval:setup}. The results therefore characterize the evaluated configurations. Broader container support, additional application domains, and alternative testing configurations would help assess how well the findings extend beyond this study.

\section{Related Work}
\label{sec:related-work}

\subhead{Hash-flooding detection and mitigation.}
Crosby and Wallach~\cite{crosby2003algorithmic} demonstrated denial of service through adversarial hash collisions. SipHash~\cite{aumasson2012siphash} provides keyed hashing for protection against such attacks, while Harm-DoS~\cite{weideman2022harmdos} identifies known weak hash algorithms in binaries and replaces them subject to compatibility checks. \tool complements these defenses by analyzing application exposure: which operations use externally influenced keys and whether collisions can accumulate under input and lifetime constraints.

\subhead{\rev{Worst-case input generation and analysis.}}
SlowFuzz~\cite{petsios2017slowfuzz} maximizes aggregate execution cost, whereas PerfFuzz~\cite{lemieux2018perffuzz} increases execution counts at individual control-flow locations; both demonstrate hash-collision generation. \rev{Singularity~\cite{wei2018singularity} synthesizes input generators for worst-case complexity. HotFuzz~\cite{blair2020hotfuzz} and Badger~\cite{noller2018badger} target Java, so we exclude them from the direct comparison. Acquirer~\cite{liu2022acquirer} combines static screening with selective symbolic execution, and ShadowProbe~\cite{xie2026shadowprobe} adds context recovery and LLM-assisted testing; we could not locate a complete public implementation of either. Both share \tool's combination of candidate discovery and execution-based validation, which \tool specializes by linking key provenance, hash behavior, and accumulation constraints to targeted collision workloads and by attributing the measured overhead to collisions through paired runs and bucket occupancy.}

\subhead{\rev{Denial of service beyond hash tables.}}
\rev{Regular-expression denial of service (ReDoS) is the most studied algorithmic-complexity attack: RENGAR~\cite{wang2023rengar} generates exploit strings from a model of vulnerable regex patterns, and PufferDoS~\cite{xu2026pufferdos} validates synthesized attack strings at the program level. \tool likewise pairs a vulnerability model with targeted input construction, but the worst case of a hash table also depends on the hash function, the bucket layout at run time, and whether the application lets colliding keys accumulate. DR.\,D~\cite{lian2025drdos} statically detects attacker data retained in long-lived objects of Java web containers, a retention question that \tool's accumulation analysis asks for hash-table keys. Protocol-level work exposes HTTP desynchronization~\cite{mu2025hdhunter} and resource exhaustion through DNS response handling~\cite{li2024tudoor} and QUIC~\cite{wang2026quic}; it targets protocol logic rather than data-structure complexity.}

\subhead{\rev{General vulnerability detection.}}
\rev{Static taint analysis is widely used to find vulnerabilities, for example across the entry functions of OS kernels~\cite{zhang2021suture}. VAScanner~\cite{zhang2024vascanner} checks whether a project reaches the vulnerable APIs of its libraries, a reachability concern that \tool shares for hash-table keys. Approaches based on large language models retrieve knowledge from past vulnerabilities~\cite{du2026vulrag} or assist static analysis~\cite{li2024llift}. None of these models hash behavior or collision accumulation; \tool bases each finding on the recovered hash function and a measured collision cost.}

\section{Conclusion}
\label{sec:conclusion}

Hash collisions can make processing untrusted input disproportionately expensive, threatening service availability. We presented \tool, an automated tool for detecting \hashdos risks in C++ software through source analysis and targeted collision validation. Its central insight is that hash weakness must be assessed together with attacker control over keys and the application's constraints on key accumulation. External data in a table does not necessarily imply control over its keys, and input limits or cleanup may prevent collisions from accumulating. \tool combines these considerations to identify candidates, then compares ordinary and colliding workloads to validate their performance impact. Our evaluation identified risks in 42 hash tables across 15 real-world C++ projects, with \rev{36} fixed or confirmed by maintainers. \tool achieved broader project coverage than the baselines and higher recall and $F_1$ on \bench. Ablation experiments supported the complementary roles of candidate analysis and collision construction. These results demonstrate the value of combining application context with performance evidence, while deployment-level impact still requires validation through the original input path and its operational constraints.

% \input{sections/10_data_availability}
% Keep all remaining floats before the references.
\FloatBarrier
\bibliographystyle{IEEEtran}
\bibliography{references}
% Author biographies (IEEEbiography) go here for the final version; TDSC counts
% them toward the page limit.
\end{document}